\documentclass[onecolumn]{article}

\usepackage{graphicx}
\usepackage{amsmath}
\usepackage{amssymb}
\usepackage{bigstrut}
\usepackage{tabularx,ragged2e,booktabs,caption,authblk}
\newcolumntype{C}[1]{>{\Centering}m{#1}}

\everymath{\displaystyle}
\usepackage{fullpage}
\usepackage{cite}
\usepackage{float}

\begin{document}

\title{Towards an attraction-based theory of collective motion}

\author{Daniel Str\"{o}mbom\thanks{\mbox{Corresponding author: stroembp@lafayette.edu}} \\\small{Department of Biology, Lafayette College,  Easton, PA 18042, USA.}}
\date{}
\maketitle
\begin{abstract}

The coordinated motion of animal groups is commonly explained by models in which individuals explicitly align their direction of travel with nearby neighbours. That explanation emerged from a sequence of impactful models and became the default before individual interactions could be measured. High-resolution tracking revealed strong responses to neighbour position but no evidence of explicit alignment in several fish species. In parallel, models showed that position-based interactions can generate aligned groups without explicit alignment. A sustained attraction-based research programme extended this capacity from aligned groups to three-dimensional structure, internal rearrangement, bistability, spontaneous switching, and collective predator evasion. It also identified asynchronous updating, anticipation, intermittent locomotion, and asymmetric sensing as mechanisms that alter the effects of attraction. Recent marching locust experiments found responses to neighbour bearing rather than explicit alignment in a system historically used to support the alignment paradigm. Here I synthesise these developments into an attraction-based account. Attraction provides positional coupling, while the timing and geometry of perception, decision-making, and locomotion convert positional information into effective directional order. Alignment may remain useful as a coarse-grained description, but need not be the underlying behavioural rule. Attraction, which forms and sustains groups, may also be a key driver of collective motion.

\end{abstract}

\section{Introduction}

Flocks, schools, herds, and swarms can remain cohesive while moving, turning, and rearranging internally \cite{Shaw1978,Heppner1974}. The standard explanation for how this works is that individuals use a combination of three local interactions. Attraction maintains cohesion, repulsion prevents collisions, and individual-level alignment drives collective motion by making individuals match the headings of their neighbours \cite{Aoki1982,HuthWissel1992,Reynolds1987,Couzin2002,Ward2016,Sumpter2010}. This explanation has produced many important results, but it has also created an ambiguity. Alignment can describe either the group-level observation that individuals move in a similar direction or an individual-level interaction in which individual animals respond directly to the direction of travel of others. The first does not imply the second \cite{Strombom2011,HerbertRead2016}. Throughout the literature on collective motion, related terms are used for both the collective state (polarisation, aligned groups, parallel motion, or parallel groups) and the individual-level interaction (alignment, explicit alignment, orientation, velocity matching, or parallel orientation). Here I use group-level alignment and individual-level alignment consistently, using these synonyms only when necessary.

The distinction between group-level alignment and individual-level alignment was difficult to test when models of collective motion were first developed. In early modelling efforts, plausible interactions were postulated, and so-called self-propelled particle models based on those interactions were used to investigate the collective patterns they produced via simulation \cite{Aoki1982,HuthWissel1992,Reynolds1987,Couzin2002}. Modern tracking and experimental control later enabled researchers to estimate how focal individuals respond to the positions, bearings, orientations, and velocities of neighbours \cite{Katz2011,HerbertRead2011,Lopez2012,HerbertRead2016}. These advances were sometimes presented as reasons to move beyond particle-based models, however, such models are still required to establish sufficiency in the modelling cycle \cite{Sumpter2012}. Statistical inference identifies candidate individual responses, while implementation in a group-level model determines whether those responses are sufficient to produce the observed collective behaviour. The alignment question shows why both steps are necessary. Position and heading are strongly correlated in aligned groups, and several different mechanisms can produce the same group-level order. Group-level alignment therefore cannot identify its own cause.

Here I argue that these empirical and theoretical developments support an attraction-based explanation of collective motion. I use ``attraction-based'' broadly for explanations in which attractive responses to neighbour position or bearing provide the main social coupling. Repulsion may also operate, and how positional information translates into group-level directional order may depend on the timing and geometry of perception, decision-making, and locomotion. The claim here is not that animals never align explicitly, it is that individual-level alignment should be demonstrated rather than inferred from group-level alignment, and that attraction has the capacity to explain collective motion beyond aggregation and the maintenance of cohesion.

\section{How alignment became the standard explanation}

The emergence of individual-level alignment as the default explanation for collective motion involved several independent lines of model-based work. In the era before computer simulation, models of collective motion tended to focus on attraction and repulsion only \cite{Parr1927,Breder1954}. Individual-level alignment first appeared in Aoki’s stochastic fish-school model, which included approach (attraction), avoidance (repulsion), and parallel orientation (individual-level alignment). Approach allowed fish to aggregate, while parallel orientation allowed the group to move together \cite{Aoki1982}. Huth and Wissel later developed a related model in which distance determined whether a fish moved away from, aligned with, or approached its neighbours \cite{HuthWissel1992}.

Reynolds independently combined collision avoidance (repulsion), velocity matching (individual-level alignment), and flock centering (attraction) to produce computer animations of flocking agents \cite{Reynolds1987}. In his framework, velocity matching was thought of as a predictive form of collision avoidance. Reynolds’s work became influential in part because it provided a clear and reusable model in which complex collective motion emerged from local rules \cite{Reynolds1987}.

The statistical physics community simplified the early biologically motivated models. The Vicsek model retained self-propulsion and local directional averaging (individual-level alignment) while removing attraction, repulsion, and other biology-inspired details \cite{Vicsek1995}. This minimal model allowed collective motion to be studied as an order--disorder transition and led to a large literature on alignment, noise, density, and symmetry breaking \cite{Czirok1997,Gregoire2003,Vicsek2012}. Individual-level alignment was the interaction responsible for directional order in the model and therefore became the main interaction studied in this and related work.

Couzin et al. brought the main components of the more biological models into a common framework. Following Aoki, Reynolds, and Huth and Wissel, they placed repulsion, attraction, and individual-level alignment in concentric behavioural zones \cite{Couzin2002}. They called the alignment interaction orientation and showed that the model produced swarms, tori/mills, and aligned groups, which they called parallel groups. Their work combined biological interpretation, three-dimensional simulation, and a clear connection between individual interactions and standard collective states. It became a common starting point for later theoretical work on group structure, leadership, information transfer, migration, and decision-making in animal behaviour \cite{Couzin2005,Vicsek2012,HerbertRead2016}.

These models addressed different questions and showed that individual-level alignment could produce coordinated motion, particularly aligned groups. The broader problem arose when this sufficient mechanism became the presumed behavioural cause of the same group-level pattern. Attraction became responsible for aggregation, repulsion for collision avoidance, and individual-level alignment for collective motion \cite{Ward2016}. The Vicsek and Couzin models supported this interpretation from the physical and biological sides of the field, respectively. Many later models used the same interaction rules for the same purposes without first determining whether explicit heading matching was necessary or demonstrably used by the animals being modelled. Alignment therefore became both a useful modelling rule and the default explanation for group-level alignment.

\section{From assumed rules to interaction data}

Automated tracking changed what could be measured directly at the individual level in moving animal groups. Earlier experimental studies quantified group shape, spacing, group-level alignment, and responses to perturbation, but could not quantify the moment-to-moment social information available to each individual \cite{Partridge1981,Parrish1999}. Three-dimensional tracking of moving starling flocks provided quantitative descriptions of large natural groups \cite{Ballerini2008}, while high-resolution trajectories from smaller groups made it possible to estimate how changes in a focal animal’s velocity depend on the relative positions and velocities of its neighbours \cite{Katz2011,HerbertRead2011,Lopez2012}. Later experiments using virtual animals allowed researchers to control social stimuli, while reviews of interaction inference argued for the need to separate candidate cues that may be strongly correlated \cite{Ioannou2012,HerbertRead2016}.

Two experimental fish studies directly questioned the role of alignment. Katz et al. found that golden shiners turned mainly in response to neighbour position and adjusted their speed in response to both position and velocity, but found no evidence of explicit individual-level alignment \cite{Katz2011}. Herbert-Read et al. similarly found position-dependent attraction and repulsion in mosquitofish and concluded that coordinated motion could emerge without an individual-level alignment response \cite{HerbertRead2011}. On the other hand, work on barred flagtails found evidence consistent with attraction and individual-level alignment \cite{Gautrais2012}, however, later studies of burst-and-coast motion separated attraction and individual-level alignment responses within the locomotor cycle \cite{Calovi2018}. Together, these studies suggest that interactions vary among species and situations, and further illustrate why group-level alignment alone cannot justify including individual-level alignment as a behavioural interaction.

Interaction inference also has important limitations, particularly because, in highly aligned groups, neighbour position, orientation, and velocity are correlated, and the group samples only a limited range of possible configurations \cite{Mann2011,HerbertRead2016}. Estimated responses may also depend on group size, body size, arena geometry, locomotor state, and the variables included in the analysis \cite{Katz2011,HerbertRead2011,Lopez2012,Romenskyy2017,Calovi2018}. Controlled experiments can separate some of these factors, but necessarily simplify other parts of the system. An inferred response is therefore a candidate interaction for a particular experimental setting, not a complete explanation of the collective motion.

When a candidate interaction has been inferred from data, it should be further investigated through the modelling cycle \cite{Sumpter2012}. A theory-based model tests whether proposed local interactions are sufficient to produce a particular type of collective motion. Data-based analysis estimates the local responses of individual animals. Those responses must then be implemented in a group-level model and compared with the collective behaviour from which they were inferred. If the model fails to reproduce the collective behaviour, this may point to a missing variable, a time-dependent response, an incorrect causal interpretation, an unaccounted-for interaction, or something else. Success in reproducing group-level collective motion shows that the proposed interactions are sufficient under the modelled conditions, but does not show that they provide the only possible explanation.

High-resolution trajectory data therefore changed the role of particle-based models rather than removing the need for them. These models connect inferred individual responses to group-level collective motion. Social interactions are also only part of a complete model. Update timing, directional persistence, response delay, field of view, speed regulation, boundary interactions, and intermittent locomotion can change the behaviour produced by the same attraction or individual-level alignment rule \cite{Newman2008,Romey2013,Strombom2011,Strombom2019,Strombom2021,Calovi2018}. Furthermore, the dimensionality of a model limits what it can show and how it should be interpreted. Several influential studies have represented experimental systems moving in two or three dimensions using one-dimensional models, including marching locusts \cite{Buhl2006} and escape waves in fish schools \cite{HerbertRead2015}. These models can isolate directional dynamics, but cannot determine whether the proposed interactions also produce realistic group shape, internal rearrangement, boundary accumulation, collisions, overtaking, or other spatial features. Direct visual comparison is useful when the model retains enough of the experimental geometry for spatial agreement or disagreement to be observed. While visual similarity alone does not establish that a mechanism or interaction is operating, a clear spatial mismatch does indicate that the model is incomplete.

\section{Alignment-free models of collective motion}

Several independent modelling approaches showed that group-level alignment could arise without individual-level alignment. Escape-and-pursuit models produced cohesive translation when individuals approached others ahead and moved away from those behind \cite{Romanczuk2009,Romanczuk2012}. Spring-like positional interactions generated ordered active crystals, while minimal cognitive models produced polar and nematic collective states through position-based decisions \cite{Ferrante2013,Huepe2015,Barberis2016}. Mutual anticipation produced coherent swarms without a conventional alignment rule \cite{Murakami2017}. Another model used the angular extent and edges of neighbours' retinal images rather than their positions and showed that these visual interactions also produced organised collective motion \cite{Bastien2020}. Although the models were different, each separated group-level alignment from explicit averaging of neighbour headings. The visual model was later implemented in robots using only input from onboard cameras. It produced collision-free group-level alignment without individual-level alignment or communication between the robots \cite{Mezey2025}. The effective alignment was explained as emerging from a combination of visual attraction and repulsion, adaptive speed, and visuomotor symmetry. This result shows that position- or projection-based interactions can be sufficient to produce organised collective motion in moving physical objects when sensing, movement, occlusion, and confinement are included in a physical system.

The local attraction model addressed the same question by removing every social interaction except attraction \cite{Strombom2011}. Particles retained directional persistence, moved at constant speed, and turned towards the local centre of mass of their neighbours. Across the parameter space, the model produced swarms, mills (tori), and aligned groups (polarised groups). Restricting perception through a blind zone also produced directed mills and rotating chains with translation and internal rearrangement \cite{Strombom2011}. The three standard collective states used to classify models based on individual-level alignment (swarms, mills/tori, and aligned groups) could therefore all be produced from attraction alone, without an individual-level alignment interaction.

The mechanism inducing group-level alignment in the original local attraction model was not identified at the time. Particles updated sequentially in random order at each time step, so later particles responded to positions already changed by earlier particles \cite{Strombom2011}. A direct comparison published several years later showed that this choice caused group-level alignment in the weak-attraction regime. Asynchronous updating produced aligned groups, whereas synchronous updating produced no cohesive groups there \cite{Strombom2019}. Attraction was therefore the only social interaction in the original model, but it operated together with asynchronous updating to produce group-level alignment. The movement of an earlier particle changed the positional information available to a later one and could thereby transfer directional information through attraction. This turned an update choice into a biological question. Animals do not necessarily observe, decide, and move in perfect synchrony, and both desert locusts and burst-and-coast fish move intermittently \cite{Bazazi2012,Calovi2018}. A discrete model may therefore represent a sequence of decisions rather than approximate a continuous process in which all individuals act synchronously. Biological models in other areas have also shown that update rules can change qualitative outcomes \cite{Durrett1994}.

These results showed what attraction alone can generate, but it remained unclear whether these states would persist without individual-level alignment as more biological detail was added. Extensions to three dimensions and nonperiodic space retained swarms, mills, and aligned groups, while repulsion produced inter-individual spacing and more realistic internal structure \cite{Strombom2015}. Other alignment-free models also produced cohesive translation or ordered translating structures \cite{Romanczuk2009,Ferrante2013}. The main question was therefore no longer whether attraction could produce group-level alignment, but which additional features allowed attraction-based models to produce aligned groups and whether different mechanisms produced observable differences.

This question led to a systematic comparison using a synchronous local attraction model as the baseline, because it did not produce aligned groups. Asynchrony, anticipation, blind zones, burst-and-glide motion, burst-and-stop motion, and individual-level alignment were added separately and compared \cite{Strombom2019,Strombom2021,Strombom2022}. Each mechanism produced aligned groups within some part of parameter space, but the resulting groups were not dynamically identical. With asynchronous updating, an individual can respond to the displacement of a neighbour that has already moved, so the neighbour's direction is represented indirectly by the difference between its earlier and current positions \cite{Strombom2019}. Anticipation makes this connection even clearer, an anticipated position combines the neighbour's current position with its expected displacement, so attraction towards that position contains a contribution related to neighbour motion. In the synchronous local attraction model, anticipation produced group-level alignment, reduced swarming and milling in parts of parameter space, and could give otherwise undirected mills a preferred direction \cite{Strombom2021}. In both cases, directional coupling emerged through positional attraction rather than explicit heading matching.

Burst-and-glide and burst-and-stop motion provided two additional routes to group-level alignment \cite{Strombom2022}. These mechanisms provide a more biologically realistic form of asynchronous updating than the random sequential updating used in \cite{Strombom2011,Strombom2019} and connect the model comparison to burst-and-coast motion in fish \cite{Calovi2018} and pause-and-go movement in locusts \cite{Bazazi2012}. In these cases, collective motion depends not only on where a neighbour is, but also on when the focal individual moves relative to that neighbour.

The mechanisms differed in how group-level alignment emerged and in how groups recovered after a strong perturbation \cite{Strombom2022}. Individual-level alignment generally produced rapid directional order. Several attraction-based mechanisms induced group-level alignment more slowly but recovered from perturbation faster than they initially aligned, individual-level alignment showed the opposite tendency. Although these responses depend on parameter values and cannot be used as universal identifiers of which mechanism is operating, they do show that the final level of group-level alignment contains less information about the underlying mechanism than transient behaviour, responses to perturbation, and changes between collective states.

\section{Beyond stable aligned groups}

A minimal model that produces a stable aligned group shows what an interaction can produce, but does not explain the dynamical flexibility observed in real moving animal groups. Groups change structure spontaneously, and localised perturbations spread through a group during collective turns and predator evasion responses \cite{Procaccini2011,Tunstrom2013,HerbertRead2015,Lecheval2018,Storms2019,Romenskyy2020,Papadopoulou2022}. Bistability, switching, and predator evasion would therefore pose more difficult challenges for attraction-based models.

Golden shiner schools switch spontaneously between milling and aligned states, with group size affecting the frequency and duration of the different states \cite{Tunstrom2013}. This phenomenon was originally modelled using a Couzin-type model that produced swarms, mills, and aligned groups across replicate simulations and parameter values, but did not produce repeated transitions between milling and aligned motion within continuous simulations. Earlier studies had generated noise-induced switching between oppositely directed states in highly idealised one-dimensional models, including models based on annular locust experiments \cite{Kolpas2007,Yates2009}, however, their dimensionality and other factors make them difficult to use in explaining the observed golden shiner switching behaviour.

Two years after the study in \cite{Tunstrom2013}, a two-dimensional attraction-repulsion model \cite{Strombom2015} was shown to produce repeated switching between milling and aligned states within simulations, but this behaviour was mentioned only anecdotally and not investigated. This observation, together with the earlier finding that golden shiners do not appear to rely on individual-level alignment \cite{Katz2011}, led to the model being adapted to the golden shiner experiments reported in \cite{Tunstrom2013}. It produced robust bistability and repeated transitions between milling and aligned motion without individual-level alignment, consistent with the experimental data \cite{Strombom2022b}. Bistability and switching occurred both in a bounded arena matching the setup in \cite{Tunstrom2013} and in boundary-free settings in which groups moved around a roosting site or in a migration direction, although group size affected the relative occurrence of milling and aligned groups.

Systematic variation of the blind angle then identified the mechanism responsible for bistability and switching in this model \cite{Strombom2022a}. Blind zones were already known to change milling behaviour in particle-based models \cite{Newman2008}. In the attraction-repulsion model, small blind zones produced swarms or mills, large blind zones produced aligned groups, and intermediate blind zones supported switching. Group size and the addition of individual-level alignment changed the region in which switching occurred, although bistability and switching remained robustly reproducible. This showed that earlier speculation suggesting that individual-level alignment may prevent bistability and switching \cite{Strombom2022b} was inaccurate.

Moving groups often transmit information and localised perturbations through the group \cite{Sumpter2008,Procaccini2011,Lecheval2018}, and in experiments with Pacific blue-eyes, a localised mechanical stimulus initiated a directional change that propagated through the school as an escape wave \cite{HerbertRead2015}. The associated model represented movement around the experimental annulus in one dimension and attributed successful propagation mainly to individual-level alignment and the increased speed of directly informed fish \cite{HerbertRead2015}. At that time, rapid information transfer was considered another phenomenon that appeared difficult to explain without individual-level alignment. However, almost a decade later, an attraction-repulsion model operating in the two-dimensional annulus parameterized to match the original experiments was shown to produce collective predator evasion without individual-level alignment \cite{Strombom2023}. Particles that detected the simulated predator moved away from it. Their displacement changed the positional interactions experienced by their neighbours, causing the reversal to spread through the group. Increasing the speed of informed individuals improved success and produced a smoother response, but was not required. For comparison, a version of that exact model based on individual-level alignment was also implemented. The models with and without individual-level alignment did not produce identical responses. Their average turning dynamics differed during the later stages of the collective manoeuvre, providing a possible way to distinguish between them experimentally \cite{Strombom2023}. Predator evasion therefore extended what models without individual-level alignment could explain, while also producing predictions beyond the occurrence of a successful group reversal.

Together, the results in this section show that neither spontaneous switching nor rapid coordination requires individual-level alignment. They further support requiring individual-level evidence and successful group-level reproduction before accepting individual-level alignment as the explanation for an observed collective behaviour.

\section{Recent convergence from marching locust experiments}

Marching locusts played a key role in connecting individual-level alignment, through the Vicsek model, to collective motion in animal groups. Experiments in an annular arena reported a density-dependent change from disordered motion, through intermittent changes in circulation direction, to coherent marching \cite{Buhl2006}. A one-dimensional model based on individual-level alignment reproduced this qualitative pattern, and the result became important evidence that the alignment-noise transition found in a minimal physics-type model could also describe collective motion in an animal group \cite{Buhl2006,Ariel2015}.

Sayin et al. recently re-examined both the proposed interaction and the density-dependent transition using field observations, laboratory experiments, immersive virtual reality, and a reanalysis of the earlier data \cite{Sayin2025}. They found that focal locusts responded to the bearings of neighbours rather than explicitly matching their headings, and that the optomotor response to wide-field motion did not explain their social response \cite{Sayin2025}. Their reanalysis also found no evidence for the previously reported density-dependent transition in collective order. This does not mean that the trajectories presented in \cite{Buhl2006} were inaccurate, but it changes how they and their summary statistics should be interpreted. Sayin et al. propose that neighbour bearings are represented as activity on a neural ring-attractor network, where competition among directional inputs produces a movement decision. They also show in a supplementary group model that interacting agents using this mechanism could produce ordered collective motion \cite{Sayin2025}.

Salahshour and Couzin developed this group-level approach in more detail \cite{Salahshour2025}. In their model, agents act as sensory inputs to one another's ring-attractor networks. Social attraction produces coherent collective motion without individual-level alignment when bearings to neighbours are represented in an allocentric reference frame, but not when represented in an egocentric reference frame. Their allocentric model also produces milling, fission-fusion behaviour, sudden changes of direction, and transitions between collective states \cite{Salahshour2025}. This provides a separate, neurobiologically motivated route through which attraction can generate group-level alignment and other types of collective motion.

These results fit the attraction-based account developed here. They show that directional order need not be specified as an individual-level alignment rule and that attraction requires an additional mechanism to convert positional information into coordinated motion. Furthermore, relative position can be expressed in terms of bearing and distance, and vice versa. Thus, relative-position-based and bearing-based models use similar social information, and technical details of how that information is represented and used may matter. For example, the local attraction model \cite{Strombom2011} is formulated in terms of an attraction vector towards the local centre of mass of neighbours. Because this vector is normalised in the heading-update formula, only its direction, or bearing towards the local centre of mass, influences the update, making the model effectively bearing-based. The collective behaviour produced by relative-position or bearing information depends on which features are retained, how they are integrated and weighted, and how they are converted into movement. Allocentric flocking uses a world-centred representation of neighbour bearings. Asynchrony, anticipation, intermittent locomotion, and asymmetric sensing through blind zones instead change how positional attraction is sampled or applied \cite{Strombom2019,Strombom2021,Strombom2022,Salahshour2025}. These mechanisms differ in their assumptions and should produce different transient behaviour. Whether locusts use the allocentric representation required by the model remains to be tested.

\begin{figure*}[ht]
\includegraphics[width=\textwidth]{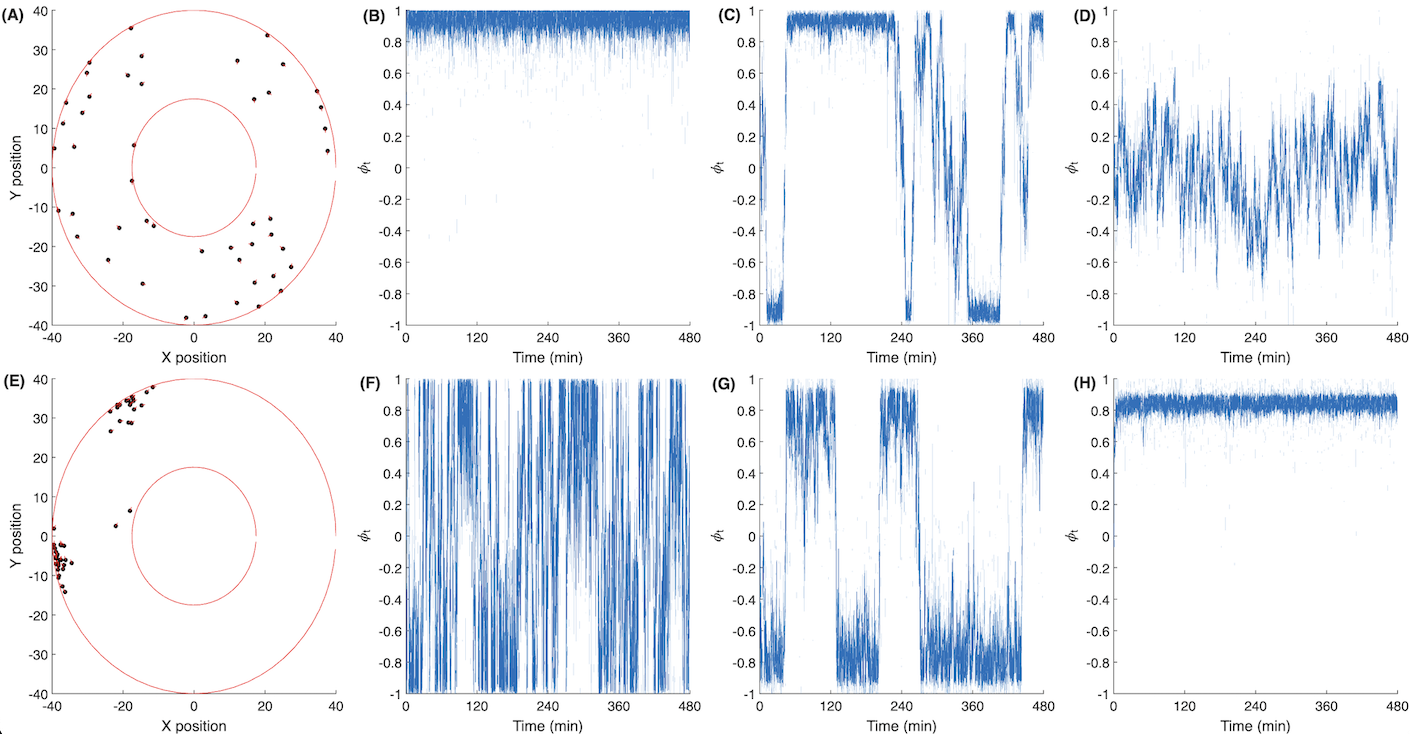}
\caption{Two illustrative models of the original locust marching experiments. The top row shows attraction and repulsion, and the bottom row shows individual-level alignment alone. (A,E) Snapshots with $N=47$. Red lines indicate the particle headings. (B-D,F-H) Signed tangential alignment during 288,000 time steps, corresponding to 480 min at 0.1 s per update, for $N=3$, $11$, and $47$ from left to right. Positive and negative values denote the two circulation directions. Attraction and repulsion produce persistent circulation at low particle numbers, intermittent ordered periods and reversals at intermediate numbers, and disordered motion at high numbers. Individual-level alignment produces the opposite qualitative density behaviour.}
\label{fig:1}
\end{figure*}

Within the local attraction modelling programme described above, the marching locust system in \cite{Buhl2006} was the only case that resisted repeated attempts to reproduce the reported results using attraction and repulsion alone. Two findings from Sayin et al. change how this failure can be interpreted. Their experiments found no evidence that locusts use individual-level alignment, and their reanalysis found no evidence for the reported density-dependent onset of collective order \cite{Sayin2025}. To illustrate this, I compare two models, one with attraction and repulsion and the other with individual-level alignment, in a two-dimensional representation of the experimental annulus used in \cite{Buhl2006}. The comparison uses the low, intermediate, and high group sizes from their simulations (three, eleven, and forty-seven, respectively. Fig. \ref{fig:1}). In the model with attraction and repulsion only, three particles settled into persistent circulation, eleven particles exhibited intermittent changes in circulation direction, and forty-seven particles remained disordered. A version of the same model with individual-level alignment only produced the original qualitative density trend, with disordered motion at low particle numbers, intermittent changes in circulation direction at intermediate numbers, and persistent circulation at high numbers. Individual-level alignment therefore reproduces the original Buhl et al. density pattern here, while the attraction-repulsion model does not.

The two models also produce different spatial patterns. Despite containing no attraction, the model based on individual-level alignment consistently forms compact groups along the outer boundary. In the attraction-repulsion model, particles remain distributed across the annulus. Visual similarity alone cannot show that a model contains the correct mechanism or interactions. Even if the models appear visually similar, detailed quantitative comparison would still be needed. However, an obvious spatial mismatch can identify a problem that a single order parameter cannot. A two-dimensional model allows examination of group distribution, boundary accumulation, and movement through the arena. A one-dimensional ring model does not permit this examination or comparison with the real experiment.

The comparison does not indicate which ingredient is missing. Physical contacts and elongated body shape can produce nematic or polar order without a behavioural rule for heading matching, as shown in models of self-propelled rods and experiments on gliding bacteria \cite{Peruani2006,Peruani2012}. Locust shape and collisions could similarly generate effective alignment. Other possibilities include intermittent locomotion, sensory range, boundary responses, and the conversion of bearing information into movement. The locust case shows why local interaction data, collective trajectories, and a group-level model that connects them are all needed.

The one-dimensional model of Buhl et al. was a reasonable idealisation of locust motion around the annulus. It showed that a local alignment rule could reproduce features of locust marching, including spontaneous reversals \cite{Buhl2006}. Sayin et al. challenged the interpretation that locusts explicitly match their neighbours’ headings and, separately, the evidence for a density-dependent onset of collective order \cite{Sayin2025}. These findings change what can be inferred from the original study, but they do not invalidate the observations or rule out alignment as an effective interaction in a coarse-grained model.

Terminology also becomes important here. Sayin et al. use ``self-propelled particle model'' mainly to describe classical models based on individual-level alignment \cite{Sayin2025}, whereas the term is often used more broadly for models of moving and interacting particles, including attraction-only and attraction-repulsion models, among many others \cite{Vicsek2012,Strombom2011}. Salahshour and Couzin also use the term more narrowly for models in which movement follows directly specified behavioural rules. However, their own model can also be viewed as a self-propelled particle model in the broader sense. The particles move through space and interact based on neighbour bearings, while their heading updates are generated by ring-attractor networks rather than by a directly specified interaction rule. Both papers therefore challenge particular assumptions commonly made in self-propelled particle models, while leaving the broader individual-based modelling approach intact.

\section{Towards an attraction-based theory of collective motion}

The modelling results reviewed here show what attraction-based models can produce and explain. Together with the empirical findings, they already support attraction as a driver of collective motion across systems, but they do not yet constitute a general theory. Such a theory must explain mathematically how positional attraction produces effective directional coupling, why the form of that coupling depends on the additional mechanism, and which measurements can distinguish among the resulting dynamics. Without this connection, it remains unclear which features of collective motion are shared across attraction-based mechanisms and which distinguish among them. This distinction would be important both for developing a general theory and for identifying the mechanism or mechanisms underlying a specific observed empirical phenomenon.

To illustrate the type of connection I have in mind, consider the example involving anticipation in \cite{Strombom2021}.

Let ${}_a \Omega_i^t$ denote the anticipated neighbours of particle $i$ at time $t$, let $|{}_a \Omega_i^t|$ be their number, let $\bar{P}_j^t$ be the position of neighbour $j$, and let $\widehat{{D}}_j^t$ be its heading. If particles move a distance $\delta$ per update and anticipate $\tau$ updates ahead, then the attraction vector towards the anticipated local centre of mass can be written as
\begin{equation}
\overline{{}_a C}_i^t=\frac{1}{|{}_a \Omega_i^t|}\sum_{j\in {}_a \Omega_i^t} \bar{P}_j^t-\bar{P}_i^t+\tau\delta\frac{1}{|{}_a \Omega_i^t|}\sum_{j\in {}_a \Omega_i^t}\hat{D}_j^t,
\end{equation}

see \cite{Strombom2021} for the derivation and further details. The first two terms represent a vector pointing towards the current centre of mass of the anticipated neighbours. The third term is proportional to their average heading and therefore has the form of an alignment-like interaction. It is not an independently specified individual-level alignment rule, it appears within the attraction vector because the particle is attracted towards anticipated rather than current positions.

This example illustrates features that may also occur in other attraction-based models. Specifically, it shows that the attractive and alignment-like contributions are coupled. Here, the alignment-like contribution depends on the anticipation time $\tau$ and the displacement per update $\delta$. Other mechanisms may similarly produce alignment-like contributions with different coefficients and mathematical forms. Asynchrony exposes an individual to positions already changed by individuals that have moved before it \cite{Strombom2019}. Intermittent locomotion similarly changes which positional displacements are available when decisions are made \cite{Calovi2018,Strombom2022}. Memory and delay retain positional information from earlier times. Blind zones change which neighbours contribute to the attraction vector \cite{Strombom2022a}. Allocentric encoding represents neighbour bearings in a world-centred frame as the focal individual turns \cite{Salahshour2025}. These mechanisms all produce directional coupling through attraction without producing identical mathematical terms.

Published simulations support this proposed dependence on mechanism. Asynchrony, anticipation, burst-and-glide motion, burst-and-stop motion, blind zones, and individual-level alignment differ in their parameter dependence, routes to group-level alignment, and recovery from perturbation \cite{Strombom2022}. The anticipation example shows one way in which an alignment-like contribution can arise within attraction, while the model comparisons show that different mechanisms inducing group-level alignment leave different dynamical signatures. This changes how alignment terms in larger-scale models can be interpreted. Such a term may describe effective directional coupling without representing an explicit behavioural rule. Its mathematical form may also contain information about the positional mechanism that produced it.

Developing this proposal into a testable theory requires experiments that separate position, bearing, body orientation, and movement direction. These variables are typically strongly correlated in freely moving aligned groups, but virtual reality and robotic agents can vary selected cues independently \cite{Ioannou2012,HerbertRead2016,Sayin2025}. Experiments should also measure response times and locomotor phases because the same positional interaction can have different effects under immediate, delayed, asynchronous, or intermittent response \cite{Calovi2018,Strombom2019}. Perturbations are particularly useful because they expose the group to configurations that are uncommon during stable aligned motion. Measurements of group-level alignment and recovery times, turning profiles during escape, switching statistics, and responses to sensory occlusion provide possible ways to distinguish among mechanisms \cite{Strombom2022,Strombom2022a,Strombom2023}.

\section{Conclusions and outlook}

Alignment became the standard explanation through a sequence of impactful biological, computer-animation, and statistical physics models \cite{Aoki1982,HuthWissel1992,Reynolds1987,Vicsek1995,Couzin2002}. These models showed that individual-level alignment can produce group-level alignment, but that does not establish that individual-level alignment is the behavioural cause of group-level alignment. Later alignment-free approaches, including escape-and-pursuit, selective-interaction, elastic, cognitive, anticipatory, visual, and local attraction models \cite{Romanczuk2009,Romanczuk2012,Ferrante2013,Huepe2015,Barberis2016,Murakami2017,Bastien2020,Strombom2011}, also produced group-level alignment. The local attraction model programme extended this work to three-dimensional group structure, internal rearrangement, bistability, switching, and predator evasion \cite{Strombom2015,Strombom2019,Strombom2021,Strombom2022,Strombom2022b,Strombom2022a,Strombom2023}.

The attraction-based alternative does not replace individual-level alignment with another universal individual-level rule. In the models described here, attraction provides the main positional coupling, but which collective dynamics it induces depends on perception, response timing, locomotion, and interaction geometry. An alignment term can therefore describe directional coupling without representing an individual-level behavioural rule. Some animals may also align explicitly, and group-level alignment alone cannot distinguish between these possibilities. Individual-level responses and group-level motion must therefore be connected through models that can be tested against both \cite{Sumpter2012}.

It will be necessary to derive systematically how different mechanisms, in combination with attraction, produce effective directional coupling, and then test the resulting predictions in simulations and experiments. Candidate mechanisms should therefore be compared with individual responses, steady group structure, internal rearrangement, recovery from perturbation, and transitions among collective states. Predictions based on these features must be tested across parameters and species before they can be used to identify mechanisms reliably. This will require connecting neural, behavioural, and individual-based descriptions rather than treating them as competing explanations. A neural mechanism explains how sensory information is converted into a movement decision. A behavioural interaction describes the resulting response of the animal. An individual-based model shows what happens when that response is repeated throughout a group. Connecting these levels is necessary for an attraction-based, or any other, theory of collective motion. Attempting to complete this theory could establish that attraction, the interaction that brings groups together and keeps them cohesive in the first place, is also the main driver of their collective motion.


\section*{Appendix A: Locust simulation model and methods}

The model is a predecessor of the two-dimensional model of collective predator evasion in \cite{Strombom2023}. It differs mainly in two respects. It lacks predator-response terms and speed differences between informed and uninformed particles, and it is parameterised for the locust experiments in \cite{Buhl2006} rather than the fish predator-evasion experiments in \cite{HerbertRead2015}. Here I first summarise the model, focusing on how its components differ from those in \cite{Strombom2023}. I then describe its parameterisation for the Buhl et al. experiments \cite{Buhl2006}, the simulation protocol, and the measures used to quantify the output.

In the model, $N$ particles move at constant speed $\delta$ in an annular arena with outer wall radius $R_A$ and inner wall radius $R_B$, with slip boundary conditions. Particles within a distance $R$ of a given particle are referred to as its neighbours. At each time step $t$, each particle first identifies its neighbours and then updates its heading based on the specified interactions and any boundary interactions. The heading update formula used here is
\begin{equation}\label{eq:1}\bar{D}_{i,t+1} =  \hat{D}_{i,t} + c \hat{C}_{i,t} + a \hat{A}_{i,t} + r_r \bar{R}_{i,t}+e\hat{\epsilon}_{i,t}, \end{equation}
where $\hat{D}_{i,t}$ is particle $i$'s normalised current heading, $\hat{C}_{i,t}$ is the normalised direction towards the local centre of mass of its neighbours, $\hat{A}_{i,t}$ is the normalised average heading of its neighbours, $\bar{R}_{i,t}$ is a local distance-dependent repulsion term, and $\hat{\epsilon}_{i,t}$ is a heading noise term. The parameters $a$, $c$, $r_r$, and $e$ specify the relative strengths of the different interaction terms. Particle $i$'s next position, $P_{i,t+1}$, is then calculated as $P_{i,t+1}=P_{i,t}+\delta\hat{D}_{i,t+1}$. For further details of the general model, see \cite{Strombom2023}.

\subsection{Parameterisation}

Buhl et al.'s arena had an outer wall diameter of 80~cm and an inner wall diameter of 35~cm, so we set the outer wall radius to $R_A=40$~cm and the inner wall radius to $R_B=17.5$~cm. They also used a locust speed of 1.9~cm/s in their model and with an update interval of 0.1~s we set the displacement per time step to $\delta=0.19$~cm. They reported an overall interaction distance of 7~cm, so we set $R=7$~cm. The Buhl et al. experiments ran for 480 minutes, corresponding to 288,000 time steps at 0.1~s per time step, this duration was used for each simulation. The relative interaction-strength parameters were as follows. For the attraction-and-repulsion case, $a=0$ (no alignment), $c=0.05$, $r_r=1$, and $e=1/25$. For the alignment-only case, $a=0.05$, $c=0$ (no attraction), $r_r=0$ (no repulsion), and $e=1/7$.

\subsection{Measures and simulations}

The instantaneous alignment of the group at time $t$ ($\phi_t$) from \cite{Strombom2023} was used to quantify collective circulation in the simulations. First, the relative orientation of each particle $i$ at time $t$ was calculated as $\chi_{i,t}=\sin^{-1}(\sin(\alpha-\beta))$, where $\alpha$ is the particle's angle and $\beta$ is the angle of the annular radius passing through the particle's position at time $t$. The instantaneous alignment of the group at time $t$ was then calculated as the average of the relative orientations of all $N$ particles at time $t$
\begin{equation}
\phi_t=\frac{2}{\pi N}\sum_{i=1}^N \chi_{i,t}.
\end{equation}

The instantaneous alignment $\phi_t$ ranges from $-1$ to $1$ and indicates whether the group is circulating clockwise or counterclockwise. Figure~\ref{fig:1} shows one representative run for each implementation at each group size used in Buhl et al.'s simulations, $N=3$, $11$, and $47$. Each simulation began with random initial positions within the annulus and random headings.

 \bibliographystyle{unsrt} 

\end{document}